\documentclass[a4paper,fleqn]{cas-sc}

\usepackage[numbers]{natbib}
\usepackage{epsfig,amssymb,amsfonts}
\usepackage{amsmath,amsfonts,amssymb}
\usepackage{graphicx}
\usepackage{url}
\usepackage{caption}
\usepackage{epstopdf}
\usepackage{braket}

\begin{document}
\let\WriteBookmarks\relax
\def\floatpagepagefraction{1}
\def\textpagefraction{.001}
\shorttitle{Temperature-aware pulse timing for GDD}
\shortauthors{D. Stefanatos and E. Paspalakis}

\title [mode = title]{Temperature-aware pulse timing for Gaussian dynamical decoupling in quantum-dot phonon baths}

\author{D. Stefanatos}[orcid=0000-0002-3945-4304]
\cormark[1]
\ead{dionisis@post.harvard.edu}
\ead[url]{https://diostef.github.io/Dionisis_Stefanatos/}

\credit{Conceptualization of this study, Methodology, Software}

\affiliation{organization={Materials Science Department, University of Patras},
        addressline={Rion},
        city={Patras},
        postcode={26504},
        country={Greece}}

\author{E. Paspalakis}[orcid=0000-0001-5206-2244]


\credit{Data curation, Writing - Original draft preparation}

\cortext[cor1]{Corresponding author}


\begin{abstract}
Dynamical decoupling suppresses decoherence by applying control pulses that shape the environmental filter experienced by a quantum system. We study a quantum-dot qubit, encoded in the ground and exciton states of a spherical GaAs/InGaAs dot, coupled to acoustic phonons with a cubic spectral density and Gaussian cutoff. The recently introduced Gaussian dynamical decoupling (GDD) sequence optimizes the pulse locations for this phonon spectrum by using the leading high-temperature Gaussian approximation to the thermal spectral kernel. Here we extend this analytical design to lower temperatures. We retain the first correction beyond the leading small-argument asymptotic form of the thermal factor and, separately, take its very-low-temperature asymptote. This yields two temperature-adapted sets of algebraic optimality equations for the pulse timings. The equations avoid repeated numerical quadrature during timing optimization, while the final performance is evaluated with the exact decoherence function. The first-correction sequence is favored at intermediate low temperatures, whereas the asymptotic sequence becomes superior in the very-low-temperature regime. A direct exact-kernel optimization benchmark confirms that the best analytical member of the GDD family remains near the exact numerical optimum for representative cases. The gains over original GDD are moderate but systematic, showing that GDD is intrinsically robust and can be refined in a controlled, temperature-aware manner.
\end{abstract}

\begin{keywords}
Quantum Control \sep Dynamical Decoupling \sep Quantum Dots \sep Exciton-Phonon Decoherence \sep Solid-State Qubits
\end{keywords}

\ExplSyntaxOn
\bool_gset_true:N \g_stm_nologo_bool
\ExplSyntaxOff
\maketitle

\section{Introduction}
\label{sec:intro}

Dynamical decoupling (DD) is a quantum control technique in which pulse sequences \cite{Viola98,Ban98} or continuous fields \cite{Kurizki08} reduce unwanted system-environment coupling. Its roots are in nuclear magnetic resonance and spin-echo methods \cite{Hanh50,Purcell54}, where $\pi$-pulses refocus static inhomogeneities or suppress environmental dephasing \cite{Meiboom58}. Here we focus on pulsed DD.

Early DD protocols used equidistant deterministic pulses, leading to periodic DD (PDD) \cite{Viola98,Ban98,Capellaro06,Witzel07}. Randomized protocols \cite{Viola05,Kern05,Jing14} and concatenated constructions \cite{Lidar05} then expanded the range of pulse-sequence designs. A central advance was Uhrig DD (UDD) \cite{UhrigPRL07,UhrigErr,Uhrig08,Sarma08}, where the pulse locations make the initial value and the first $n$ derivatives of the filter function vanish. UDD has been verified experimentally \cite{Biercuk09,Du09,Lange10}, and optimized noise filtration DD (OFDD) uses a related filter-based criterion \cite{Uys09}. These universal protocols do not require detailed spectral information. When the noise spectrum is known, however, the pulse timings can instead be chosen to minimize the decoherence function itself. This spectrum-adapted strategy has been used in experiments with measured noise spectra \cite{Biercuk09} and in theoretical studies of power-law \cite{Pasini10} and Ohmic \cite{Pan10} baths. Further progress includes multi-axis constructions \cite{West10}, genetic algorithms \cite{Lidar13}, machine-learning and reinforcement-learning approaches \cite{Moritz17,Peng22}, composite-pulse robustification \cite{Genov17}, numerical pulse optimization \cite{Cappellaro18,Yang22}, continuous DD optimization \cite{Cai22,Morazotti24}, tests on IBM quantum processors \cite{Lopez22,Ezzell23}, recent analyses of spin-boson models \cite{BurgarthDD1}, and DD-protected quantum gates \cite{Wang25}.

Semiconductor quantum dots are a mature solid-state platform for quantum technologies \cite{Michler17}. They provide tunable, high-purity single-photon sources for quantum communication \cite{Senellart17} and discrete levels for qubit encoding \cite{Burkard23}, while remaining compatible with semiconductor integration. Their performance is nevertheless limited by decoherence \cite{Burkard23}. For excitonic quantum dots, ultrafast multipulse control has been studied as a route to protect optical coherence against phonon-induced dephasing \cite{Hodgson08}, and pulse-timing constraints are known to be relevant when comparing optimized protocols in realistic settings \cite{Hodgson10}. Photon-echo experiments further demonstrate coherent manipulation of excitonic dephasing and rephasing on picosecond time scales \cite{Kosarev20}.

We consider a two-level system encoded in the ground and exciton states of a spherical GaAs/InGaAs quantum dot coupled to acoustic phonons. We build on the recently introduced Gaussian dynamical decoupling (GDD) sequence \cite{StefanatosPaspalakisGDD}, which optimizes pulse locations for this spectral density after replacing the thermal spectral kernel by its leading high-temperature Gaussian form. This approximation is accurate over a broad high- and intermediate-temperature range, but it is not the appropriate asymptotic description at very low temperature. We therefore derive temperature-adapted optimality equations from two complementary approximations: the first correction beyond the leading small-argument expansion of the thermal factor and the constant asymptotic limit reached at very low temperature. The resulting equations retain the algebraic simplicity of GDD while incorporating the operating temperature of the phonon bath. Exact evaluations of the decoherence function reveal a clear hierarchy: the first-correction sequence is favored at intermediate low temperatures, the asymptotic sequence is favored at very low temperatures, and the original GDD remains close to both. A direct exact-kernel benchmark shows that these analytical timing rules are also close to the exact numerical optimum in representative regimes, reinforcing the interpretation of temperature-adapted GDD as a controlled refinement of a robust spectrum-adapted design.

The paper is organized as follows. Section \ref{sec:GDD} introduces the quantum-dot dephasing model and summarizes the original GDD construction. Section \ref{sec:low_T} derives the lower-temperature and very-low-temperature optimality conditions. Section \ref{sec:results} presents the numerical comparison between UDD, GDD, and the temperature-adapted GDD variants using the exact decoherence function. Section \ref{sec:conclusion} concludes the paper.

\section{Gaussian dynamical decoupling}
\label{sec:GDD}

We consider a two-level system implemented by the ground $ |0\rangle $ and exciton $ |X\rangle $ states of a quantum dot. In such systems, experimental investigations \cite{Ramsay10b,Ramsay11} identify the interaction with acoustic phonons as a principal dephasing mechanism
\begin{equation}
\label{coupling}
\hat{H}_I = \frac{1}{2}\hat{\sigma}_z \sum_q (g_q \hat{b}_q + g_q^* \hat{b}_q^{\dagger}),
\end{equation}
where $ \hat{b}_q $ ($ \hat{b}_q^{\dagger} $) is the annihilation (creation) operator for the acoustic phonon mode with wavevector $q$, and $g_q$ is the exciton-phonon coupling matrix element. This interaction is characterized by the spectral density $ J(\omega) = \sum_q |g_q|^2 \delta(\omega - \omega_q) $, which gives the distribution of phonon modes coupled to the dot. For spherical GaAs/InGaAs quantum dots it takes the form \cite{Nazir16,Luker19,Ramsay10b}
\begin{equation}
\label{sdensity}
J(\omega) = \alpha \omega^{3} e^{-\left(\frac{\omega}{\omega_{c}}\right)^{2}}
\end{equation}
with coefficient
\begin{equation}
\label{J0}
\alpha = \frac{\hbar A}{\pi k_B}
\end{equation}
and typical parameter values $A = 11.2 \ \text{fs/K} $, $ \hbar \omega_c = 2 \ \text{meV} $.
The cubic factor reflects the acoustic-phonon density of states, while the Gaussian cutoff at higher frequencies arises from the finite quantum-dot size.

The interaction is often written with the projector $\ket{X}\bra{X}$ instead of $\hat{\sigma}_z/2=(\ket{X}\bra{X}-\ket{0}\bra{0})/2$. The two forms are equivalent for the present dephasing problem because $\ket{X}\bra{X}=\hat{\sigma}_z/2+I/2$, and the identity contribution can be removed as an irrelevant common term. Consistently, in Ref. \cite{Nazir16} an initial linear combination of $\ket{X}\bra{X}$ and $\ket{0}\bra{0}$ is reduced by subtracting an operator proportional to the identity, leaving the exciton projector as the relevant coupling term.

Let $t$ denote the total evolution time of the quantum-dot qubit coupled to the phonon environment. The dynamical decoupling sequence consists of $n$ instantaneous $\pi$-pulses, applied at instances $0 < t_1 < t_2 < \ldots < t_n < t$. In the following we use the normalized timings $\delta_j=t_j/t$ and also define $\delta_0=0$ and $\delta_{n+1}=1$, corresponding to the initial and final times, respectively. The decoupling is achieved because each pulse essentially inverts the sign of the interaction in the coupling Hamiltonian (\ref{coupling}). The coherence decay under a DD sequence is quantified by the decoherence factor
\begin{equation}
\label{DF}
\mathrm{DF} = e^{-2\chi(t)},
\end{equation}
where
\begin{equation}
\label{chi_int}
\chi(t)=\int_{0}^{\infty} \frac{S(\omega)}{\omega^{2}} \left|y_{n}(\omega t)\right|^{2} d \omega
\end{equation}
is the decoherence function \cite{UhrigPRL07,Uhrig08}.
Thus, a smaller $\chi(t)$ corresponds to a larger decoherence factor and better coherence preservation.
The noise spectrum $S(\omega)$ depends on the bath spectral density through the relation
\begin{equation}
\label{S}
S(\omega) = \frac{1}{4}J(\omega) \coth{\left(\frac{\beta \hbar\omega}{2}\right)},
\end{equation}
with
\begin{equation}
\label{beta}
\beta = \frac{1}{k_BT}
\end{equation}
denoting the inverse bath temperature. The filter function $y_{n}(\omega t)$ for $n$ pulses is given by
\begin{equation}
\label{filter}
y_{n}(\omega t) = 1 + (-1)^{n+1} e^{i \omega t} + 2 \sum_{j=1}^{n}(-1)^{j} e^{i \omega t \delta_{j}}  = \sum_{j=0}^{n+1}2^{q_j}(-1)^{j} e^{i \omega t \delta_{j}},
\end{equation}
where the coefficients
\begin{equation}
\label{q}
q_j=
\begin{cases}
0, & \text{if} \quad j= 0, n+1 \\
1, & \text{if} \quad j \in \left\{1, 2, \ldots,n\right\}
\end{cases}
\end{equation}
are used, following Refs. \cite{Pasini10,Pan10}, to express the filter function compactly and uniformly for all timings.

Uhrig \cite{UhrigPRL07} derived equations for the timings $\delta_j$ minimizing the first $n$ derivatives of the filter function at $t=0$,
\begin{equation}
\label{Utimings}
\sum_{j=0}^{n+1}2^{q_j}(-1)^{j} \delta_{j}^m = 0, \quad m = 1, 2, \ldots, n,
\end{equation}
with corresponding solutions expressed by the elegant
formula
\begin{equation}
\label{Uhrig}
\delta_j = \sin^2\left[\frac{\pi j}{2(n+1)}\right].
\end{equation}
Note that the first term in the sum (\ref{Utimings}) is zero since $\delta_0 = 0$, but we include it to keep the same compact endpoint convention used throughout the paper.
The resulting Uhrig dynamical decoupling (UDD) sequence is universal, in the sense that it is obtained from a requirement on the filter function and is therefore agnostic to the bath. 
Later studies discovered decoupling sequences minimizing the decoherence function for specific power-law \cite{Pasini10} and Ohmic \cite{Pan10} noise spectra. Following the spirit of these studies, in our recent work \cite{StefanatosPaspalakisGDD} we derived optimality conditions for the timings $\delta_j$ minimizing the decoherence function (\ref{chi_int}) for the spectral density (\ref{sdensity}) of the phonon bath for semiconductor quantum dots. We briefly summarize the ingredients needed here.

Using the spectral density (\ref{sdensity}), the kernel multiplying the squared filter function in Eq. (\ref{chi_int}) takes the form
\begin{equation}
\label{spectral}
\frac{S(\omega)}{\omega^{2}} =\frac{1}{4}\alpha \omega \coth{\left(\frac{\beta\hbar \omega}{2}\right)} e^{-\left(\frac{\omega}{\omega_{c}}\right)^{2}}.
\end{equation}
The original GDD construction \cite{StefanatosPaspalakisGDD} used the leading high-temperature ($\beta\hbar \omega_{c} \ll 1$) approximation $\coth{(\beta\hbar \omega/2)}\approx 2/(\beta \hbar\omega)$, resulting in the Gaussian kernel
\begin{equation}
\label{gaussian}
\frac{S(\omega)}{\omega^{2}} \approx \frac{\alpha}{2\beta\hbar} e^{-\left(\frac{\omega}{\omega_{c}}\right)^{2}}.
\end{equation}
With Eqs. (\ref{filter}) and (\ref{gaussian}), the decoherence function can be written analytically as a function of the pulse locations. The stationarity conditions $\partial \chi/\partial \delta_{m}=0$ lead to
\begin{equation}
\label{optimality}
\sum_{j = 0}^{n+1}2^{q_j-1}(-1)^{j} (\delta_{m}-\delta_{j}) e^{-\left[\frac{\omega_{c} t\left(\delta_{m}-\delta_{j}\right)}{2}\right]^{2}} = 0, \quad m = 1, 2, \ldots, n.
\end{equation}
Note that in the above summation the term corresponding to $j = m$ is zero. These equations are different from Eqs. (\ref{Utimings}) for UDD, which give the Uhrig timings (\ref{Uhrig}). Eqs. (\ref{optimality}) incorporate the Gaussian spectral function (\ref{gaussian}) and for this reason the resulting pulse sequence is referred to as Gaussian dynamical decoupling (GDD). Solving these equations gives the GDD sequence, which was shown in Ref. \cite{StefanatosPaspalakisGDD} to outperform universal UDD for the considered phonon bath when the performance is evaluated with the exact spectral kernel.

\section{Lower and very low temperature corrections}

\label{sec:low_T}

Equation (\ref{gaussian}) is controlled by the leading high-temperature form of the thermal factor. To extend the analytical design away from this limit, we first retain the next term in the small-argument asymptotic expansion
\begin{equation}
\label{thermal_expansion}
\coth{\left(\frac{\beta \hbar\omega}{2}\right)} \approx \frac{2}{\beta \hbar\omega} + \frac{\beta \hbar\omega}{6}.
\end{equation}

\begin{center}
  \includegraphics[width=0.62\textwidth]{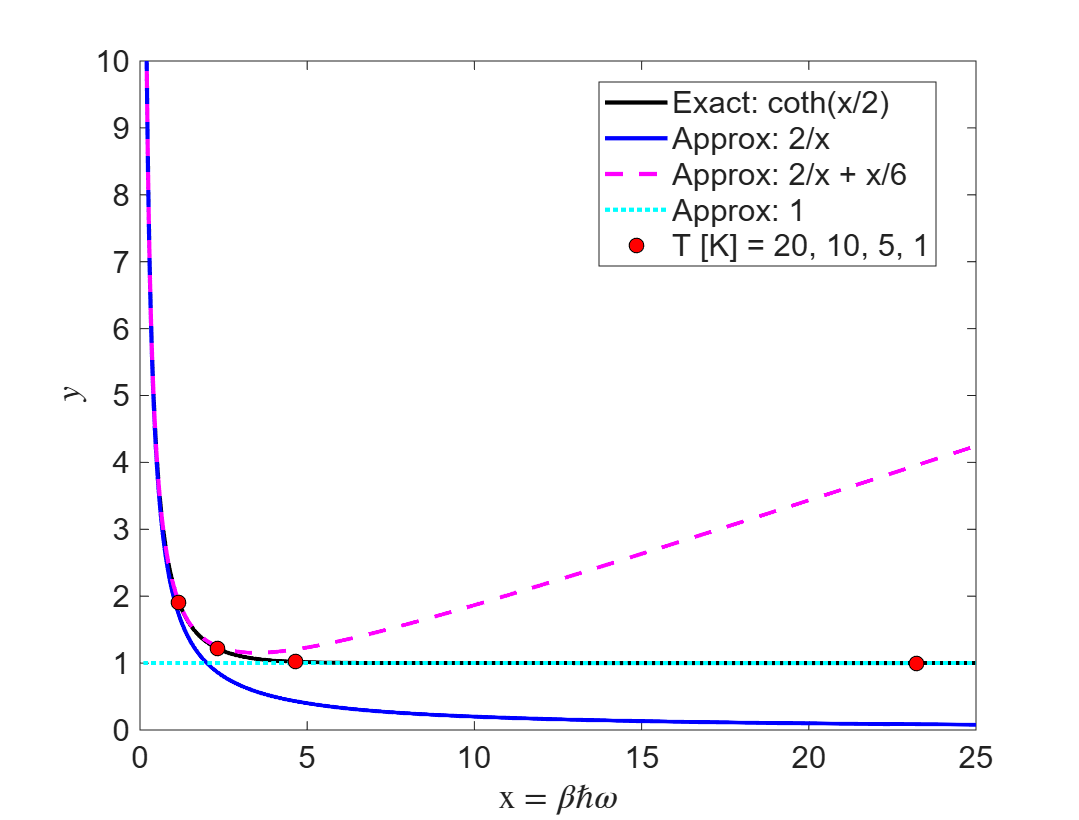}
  \vspace{-0.3cm}
  \captionof{figure}{Thermal factor $\coth(x/2)$, with $x=\beta\hbar\omega$, and the approximations used to derive the corresponding decoupling sequences: the leading high-temperature form $2/x$ used for GDD, the corrected small-argument form $2/x+x/6$, and the very-low-temperature asymptote $1$. The red circles indicate $x_c=\hbar\omega_c/(k_B T)$ for $T=20,10,5,1\ \text{K}$, from left to right, with $\omega_c=2\ \text{meV}/\hbar\approx3.0385\ \text{ps}^{-1}$.}
  \label{fig:approx}
\end{center}

The expansion (\ref{thermal_expansion}) should be understood as a small-argument asymptotic approximation retained up to the first correction beyond the leading high-temperature term. Figure \ref{fig:approx} summarizes the thermal approximations used in the three timing constructions. The exact function $\coth(x/2)$ (black solid line) is monotonically decreasing, whereas $2/x+x/6$ (magenta dashed line) first decreases and then increases; its minimum is located at $x=2\sqrt{3}\approx3.46$. The red circles mark the values $x_c=\hbar\omega_c/(k_B T)$ corresponding to $T=20,10,5,1\ \text{K}$ for the cutoff frequency $\omega_c=2\ \text{meV}/\hbar\approx3.0385\ \text{ps}^{-1}$. 
The high-temperature approximation $2/x$ (blue solid line) maintains a 2\% error or smaller relative to the exact for $x \le 0.495$, which corresponds strictly to temperatures of $T \gtrsim 46.9\text{ K}$ for the specific $\omega_c$. The lower-temperature approximation $2/x+x/6$ (magenta dashed line) remains within a 2\% error margin for $x \le 2.16$, which corresponds to temperatures $T \gtrsim 10.7\text{ K}$. The constant asymptote (cyan dotted line) expressing the very-low-temperature approximation has a 2\% error or smaller for $x \ge 4.60$, corresponding to the temperature regime $T \lesssim 5.05\text{ K}$. We conclude that between roughly $10$ and $50\ \text{K}$ the lower-temperature correction is more faithful to the thermal factor,  whereas below $5\ \text{K}$ the very-low-temperature correction becomes the relevant limiting description.


Substituting Eq. (\ref{thermal_expansion}) into Eq. (\ref{spectral}) gives
\begin{equation}
\label{spectral_expanded}
\frac{S(\omega)}{\omega^2} \approx \frac{\alpha}{2\beta\hbar} e^{-\left(\frac{\omega}{\omega_c}\right)^2} \left[ 1 + 2\gamma \left(\frac{\omega}{\omega_c}\right)^2 \right],
\end{equation}
where we have introduced the dimensionless low-temperature correction parameter
\begin{equation}
\label{gamma}
\gamma = \frac{(\beta \hbar \omega_c)^2}{24}.
\end{equation}
The squared magnitude of the filter function, appearing in the integral (\ref{chi_int}), is
\begin{eqnarray}
\label{y2}
\left|y_{n}(\omega t)\right|^{2} &=& y_{n}(\omega t)y^*_{n}(\omega t) \nonumber\\
&=& \sum_{j=0}^{n+1}2^{q_j}(-1)^{j}e^{i \omega t \delta_{j}} \sum_{k=0}^{n+1}2^{q_k}(-1)^{k} e^{-i \omega t\delta_{k}} \nonumber\\
&=& \sum_{j=0}^{n+1} \sum_{k=0}^{n+1}2^{q_j+q_k}(-1)^{j+k} e^{i \omega t\left(\delta_{j}-\delta_{k}\right)}\nonumber\\
&=& \sum_{j=0}^{n} \sum_{k>j}^{n+1}2^{q_j+q_k}(-1)^{j+k} [e^{i \omega t\left(\delta_{j}-\delta_{k}\right)} + e^{i \omega t\left(\delta_{k}-\delta_{j}\right)}] + \sum_{j=0}^{n+1}2^{2q_j}(-1)^{2j} \quad (\text{diagonal terms})\nonumber\\
&=& \sum_{j=0}^{n} \sum_{k>j}^{n+1}2^{q_j+q_k+1}(-1)^{j+k}\cos{\left[\omega t\left(\delta_{k}-\delta_{j}\right)\right]} + 4n+2 \quad (\text{diagonal terms}).
\end{eqnarray}

Substituting the corrected spectral function (\ref{spectral_expanded}) and the expanded filter function $|y_n(\omega t)|^2$ from Eq. (\ref{y2}) into the integral (\ref{chi_int}) for the decoherence function, we can evaluate it term-by-term
\begin{eqnarray}
\label{chi_corrected}
\chi(t)
&=& \frac{\alpha}{2\beta\hbar}\Bigg\{\sum_{j=0}^{n} \sum_{k>j}^{n+1}2^{q_j+q_k+1}(-1)^{j+k} \int_{0}^{\infty} e^{-\left(\frac{\omega}{\omega_{c}}\right)^{2}} \left[ 1 + 2\gamma \left(\frac{\omega}{\omega_c}\right)^2 \right]\cos{\left[\omega t\left(\delta_{k}-\delta_{j}\right)\right]} d \omega  \nonumber \\
&+& (4n+2)\int_{0}^{\infty} e^{-\left(\frac{\omega}{\omega_{c}}\right)^{2}} \left[ 1 + 2\gamma \left(\frac{\omega}{\omega_c}\right)^2 \right] d \omega \Bigg\}\nonumber \\
&=& \frac{\alpha\omega_c}{\beta\hbar}\sqrt{\pi}\Bigg\{\sum_{j=0}^{n} \sum_{k>j}^{n+1}2^{q_j+q_k-1}(-1)^{j+k} e^{-\left[\frac{\omega_{c} t\left(\delta_{k}-\delta_{j}\right)}{2}\right]^{2}} \Bigg [ 1 + \gamma \Bigg ( 1 - \frac{\omega_{c}^2 t^2\left(\delta_{k}-\delta_{j}\right)^2}{2} \Bigg ) \Bigg ] \nonumber \\
&+& \left(n+\frac{1}{2}\right)(1 + \gamma) \Bigg \},
\end{eqnarray}
where we have utilized the integrals
\begin{equation}
\int_{0}^{\infty} e^{-a x^{2}} \cos(bx)\,dx=\frac{1}{2} \sqrt{\frac{\pi}{a}} e^{-\frac{b^{2}}{4 a}}
\end{equation}
and
\begin{equation}
\int_{0}^{\infty} x^2 e^{-a x^{2}} \cos(bx)\,dx = -\frac{d}{da}\left[\int_{0}^{\infty} e^{-a x^{2}} \cos(bx)\,dx\right]=\frac{\sqrt{\pi}}{4a^{3/2}} e^{-\frac{b^{2}}{4 a}}\left ( 1 - \frac{b^2}{2a}\right).
\end{equation}

Equation (\ref{chi_corrected}) is the analytical cost function associated with the first thermal correction. It replaces repeated numerical quadrature during timing optimization by a finite sum over pairwise pulse separations, while the exact integral is still used below to assess performance.
The minimizing conditions are obtained by equating to zero the partial derivatives of $\chi(t)$ with respect to the pulse timings.
The terms in Eq. (\ref{chi_corrected}) that depend on a given $\delta_m$, with $m=1,2,\ldots,n$, can be collected as
\begin{eqnarray}
\label{terms}
&&\sum_{k>m}^{n+1}2^{q_m+q_k-1}(-1)^{m+k} e^{-\left[\frac{\omega_{c} t\left(\delta_{k}-\delta_{m}\right)}{2}\right]^{2}} \Bigg [ 1 + \gamma \Bigg ( 1 - \frac{\omega_{c}^2 t^2\left(\delta_{k}-\delta_{m}\right)^2}{2} \Bigg ) \Bigg ] \nonumber \\
&+& \sum_{j=0}^{m-1}2^{q_j+q_m-1}(-1)^{j+m} e^{-\left[\frac{\omega_{c} t\left(\delta_{m}-\delta_{j}\right)}{2}\right]^{2}}\Bigg [ 1 + \gamma \Bigg ( 1 - \frac{\omega_{c}^2 t^2\left(\delta_{m}-\delta_{j}\right)^2}{2} \Bigg ) \Bigg ] \nonumber \\
&=& \sum_{j\neq m}^{n+1}2^{q_j+q_m-1}(-1)^{j+m} e^{-\left[\frac{\omega_{c} t\left(\delta_{m}-\delta_{j}\right)}{2}\right]^{2}}\Bigg [ 1 + \gamma \Bigg ( 1 - \frac{\omega_{c}^2 t^2\left(\delta_{m}-\delta_{j}\right)^2}{2} \Bigg ) \Bigg ],
\end{eqnarray}
where the final expression is obtained by changing the summation index from $k$ to $j$ in the first sum. Differentiating this expression gives the stationarity equations
\begin{equation}
\label{optimality_corrected}
\sum_{j = 0}^{n+1}2^{q_j-1}(-1)^{j} (\delta_{m}-\delta_{j}) e^{-\left[\frac{\omega_{c} t\left(\delta_{m}-\delta_{j}\right)}{2}\right]^{2}} \left[ 1 + \gamma \Bigg (3 - \frac{\omega_c^2 t^2(\delta_m - \delta_j)^2}{2} \Bigg ) \right] = 0, \quad m = 1, 2, \ldots, n.
\end{equation}
The bracketed term proportional to $\gamma$ shows how the first thermal correction modifies the effective pairwise pulse balance. For $\gamma=0$ the GDD optimality conditions (\ref{optimality}) are recovered. The summation in Eq. (\ref{optimality_corrected}) can be written over all indices because the $j=m$ term vanishes.

In the very-low-temperature limit ($T \to 0$, or $\beta \hbar \omega_c \gg 1$), the thermal factor approaches unity for the relevant finite frequencies,
\begin{equation}
\label{coth_limit}
\coth{\left(\frac{\beta \hbar\omega}{2}\right)} \approx 1,
\end{equation}
depicted by the cyan dotted line in Fig. \ref{fig:approx}. In the strict $T=0$ limit this replacement is exact for all finite frequencies, so the sequence obtained below is the exact zero-temperature stationarity condition within the present pure-dephasing model.
Using this approximation in Eq. (\ref{chi_int}) along with the relation
\begin{equation}
\label{dawson_identity}
\int_0^\infty u e^{-a u^2} \cos(bu)\,du = \frac{1}{2a} \left[ 1 - \frac{b}{\sqrt{a}} F\left(\frac{b}{2\sqrt{a}}\right) \right],
\end{equation}
where $F(x)$ is Dawson's integral (or the Dawson function), defined as \cite{NIST:DLMF}
\begin{equation}
\label{dawson_def}
F(x) = \frac{1}{2}\int_0^{\infty} e^{-u^2/4}\sin{(xu)}\,du = e^{-x^2} \int_0^x e^{u^2}\,du = \frac{\sqrt{\pi}}{2}e^{-x^2}\operatorname{erfi}(x),
\end{equation}
this gives
\begin{equation}
\label{chi_vlt}
\chi(t) = \frac{\alpha\omega_c^2}{2} \Bigg\{ \sum_{j=0}^{n} \sum_{k>j}^{n+1} 2^{q_j+q_k-1} (-1)^{j+k} \left[ 1 - \omega_c t(\delta_k - \delta_j) F\left(\frac{\omega_c t(\delta_k - \delta_j)}{2}\right) \right] + n + \frac{1}{2} \Bigg\}.
\end{equation}
The final form in Eq. (\ref{dawson_def}) expresses the Dawson function in terms of the imaginary error function $\operatorname{erfi}(x)$, which is available in standard numerical libraries such as MATLAB.

To determine the optimal pulse timings, we require the first derivative of the decoherence function with respect to the position of the $m$-th pulse to vanish ($\partial\chi/\partial\delta_m = 0$). Working as before and using the following relation for the derivative of the Dawson function
\begin{equation}
\label{dawson_derivative}
\frac{d}{dx} F(x) = 1 - 2x F(x),
\end{equation}
we obtain the stationarity equations for the very-low-temperature regime,
\begin{equation}
\label{optimality_vlt}
\sum_{j = 0}^{n+1} 2^{q_j-1} (-1)^{j} \left\{ \omega_c t(\delta_m - \delta_j) + \left[2 - \omega_c^2 t^2(\delta_m - \delta_j)^2\right] F\left[\frac{\omega_c t(\delta_m - \delta_j)}{2}\right] \right\} = 0, \quad m = 1, 2, \ldots, n.
\end{equation}
In Eq. (\ref{optimality_vlt}) the summation is extended over all indices, since for $j = m$ the corresponding term is zero because $F(0) = 0$.
These equations give the corresponding pairwise balance condition and can be solved without evaluating the decoherence integral during each root-finding step.

We close this section by pointing out that uncertainties in temperature $T$ shift the effective correction parameter $\gamma$, affecting the timings of the lower-temperature protocol, while the very-low-temperature protocol is independent of the specific temperature. Uncertainties in frequency $\omega_c$ affect both $\gamma$ and the dimensionless time $\omega_c t$, perturbing thus the roots of the analytical optimality equations for both protocols.

\section{Numerical results}
\label{sec:results}

We use $\omega_c = 2 \ \text{meV}/\hbar\approx3.0385 \ \text{ps}^{-1}$ and $A = 11.2 \ \text{fs/K}$, typical for GaAs/InGaAs quantum dots \cite{Nazir16,Luker19,Ramsay10b}. In Eqs. (\ref{optimality}), (\ref{optimality_corrected}) and (\ref{optimality_vlt}), the cutoff frequency and total duration enter through the product $\omega_c t$. We therefore keep the quantum-dot cutoff fixed and vary the evolution time, considering $t=1$ and $3\ \text{ps}$. For each duration and pulse number $n$, we compute UDD, original GDD, the lower-temperature corrected sequence, and the very-low-temperature sequence. The GDD variants are obtained by solving their stationarity equations with MATLAB \texttt{fsolve}; accepted solutions are checked for ordering, small stationarity residuals, and reduction of the corresponding analytical cost relative to the UDD initial guess. The timing equations are dimensionless: original GDD and the zero-temperature limit depend on the bath and duration only through $\omega_c t$, while the first-correction sequence also depends on $\beta\hbar\omega_c$ through $\gamma$. This scaling makes the construction directly transferable to systems with the same cubic-Gaussian spectral shape but different cutoff frequencies.

\begin{center}
\begin{minipage}[t]{0.45\textwidth}
  \centering\textbf{(a)}\\[0.5ex]
  \includegraphics[width=\linewidth]{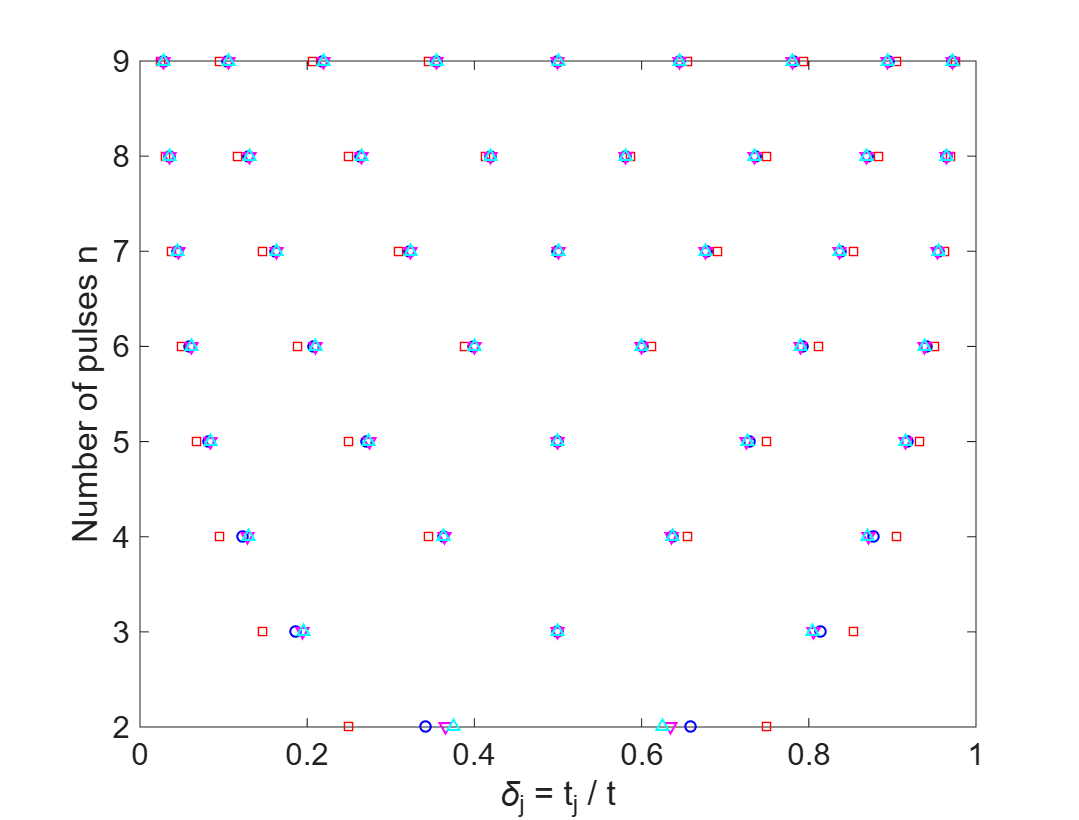}
\end{minipage}\hfill
\begin{minipage}[t]{0.45\textwidth}
  \centering\textbf{(b)}\\[0.5ex]
  \includegraphics[width=\linewidth]{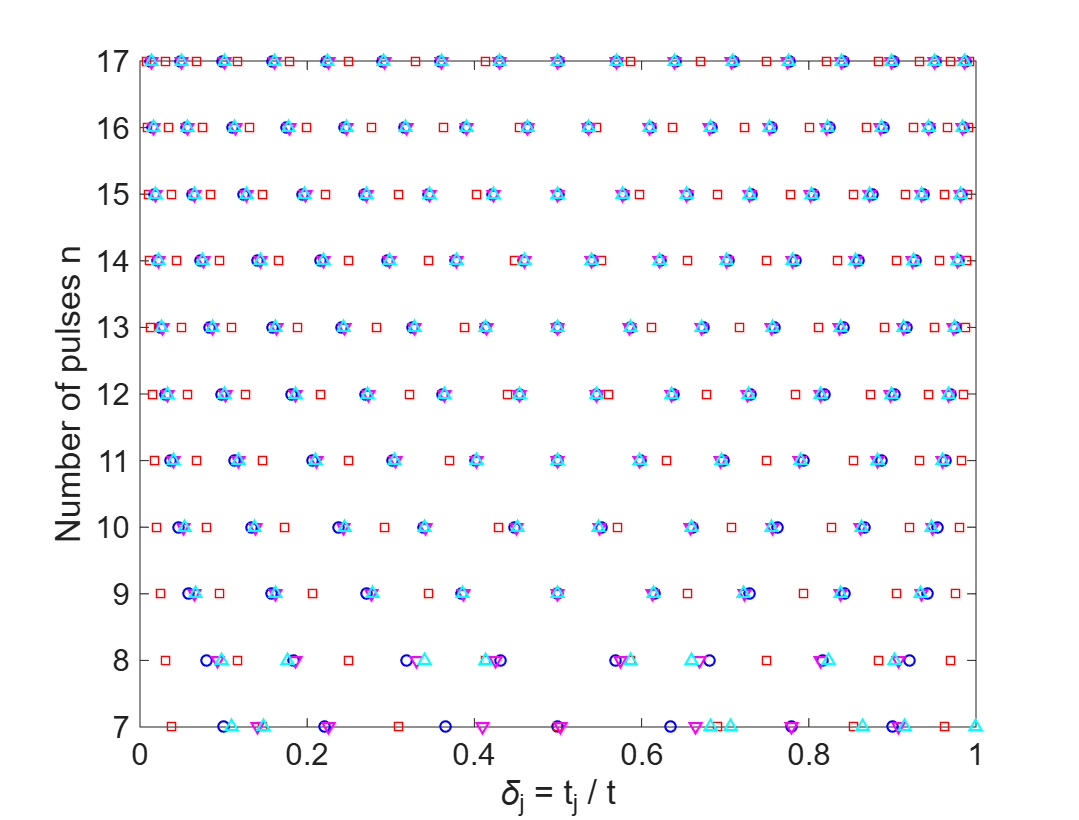}
\end{minipage}
\captionof{figure}{Pulse timings $\delta_j = t_j/t$ versus pulse number $n$ for UDD (red squares), original GDD (blue circles), the lower-temperature corrected GDD sequence at $T=10\ \text{K}$ (magenta downward-pointing triangles), and the very-low-temperature GDD sequence (cyan upward-pointing triangles), for two total evolution times: (a) $t=1\ \text{ps}$ and (b) $t=3\ \text{ps}$.}
\label{fig:timings}
\end{center}

Figure \ref{fig:timings} displays the optimal normalized timings. The lower-temperature correction is shown for $T=10\ \text{K}$, because temperature enters only Eq. (\ref{optimality_corrected}); UDD, original GDD, and the very-low-temperature sequence are independent of $T$. For both durations, the GDD sequence and its corrections differ most clearly at smaller pulse numbers and become increasingly close as $n$ grows. They also approach UDD for sufficiently large $n$, as expected when the filter function is forced to vanish over the frequency window in which $S(\omega)/\omega^2$ is appreciable. For reproducibility reasons we give the optimal very-low-temperature sequence for the representative case $t=1 \text{ ps}$ and $n=4$; it is $[0.1303, 0.3633, 0.6367, 0.8697]$.

The analysis assumes ideal instantaneous $\pi$-pulses. In excitonic quantum dots, finite pulse widths and minimum interpulse separations can affect the practical ranking of DD protocols \cite{Hodgson10}. The corrected timings in Fig. \ref{fig:timings} remain close to original GDD and do not introduce an obvious additional clustering of pulses at the interval edges. Thus the temperature corrections do not appear to create a new timing bottleneck at the ideal-sequence level. A full constrained optimization with finite-width pulses is a natural experimental refinement, but it is beyond the scope of the present analytical comparison.

\begin{center}
\begin{minipage}[t]{0.45\textwidth}
  \centering\textbf{(a)}\\[0.5ex]
  \includegraphics[width=\linewidth]{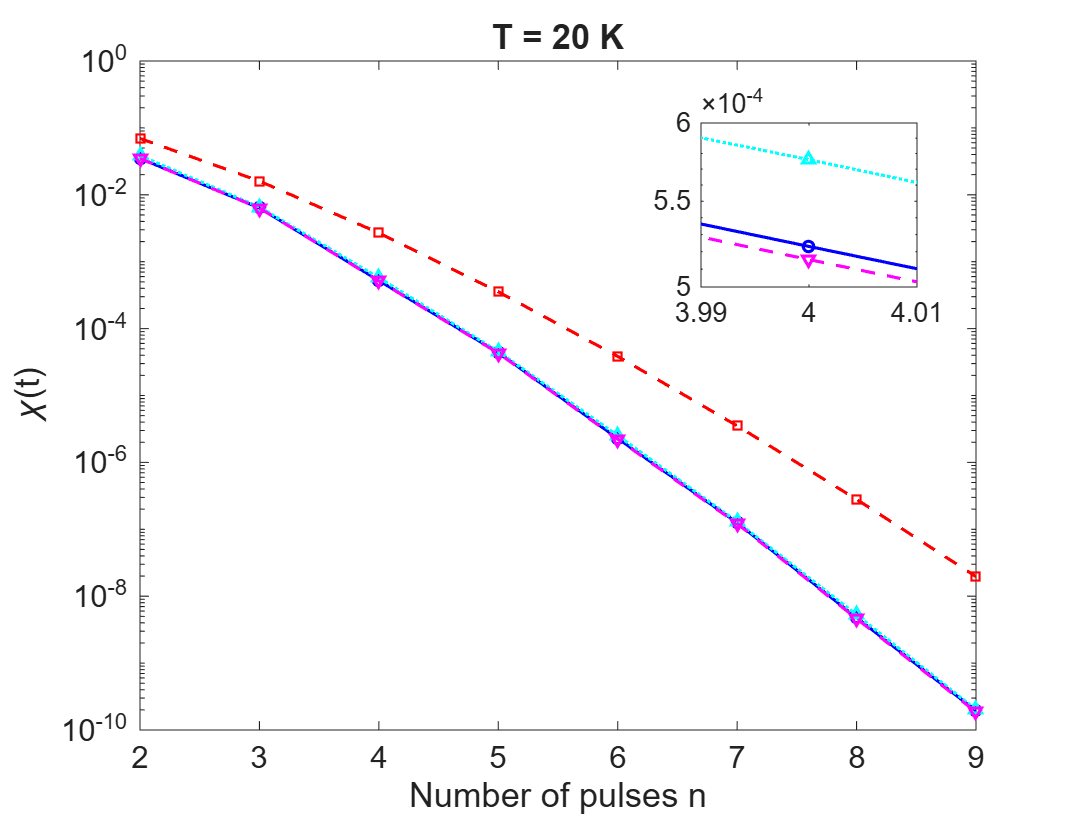}
\end{minipage}\hfill
\begin{minipage}[t]{0.45\textwidth}
  \centering\textbf{(b)}\\[0.5ex]
  \includegraphics[width=\linewidth]{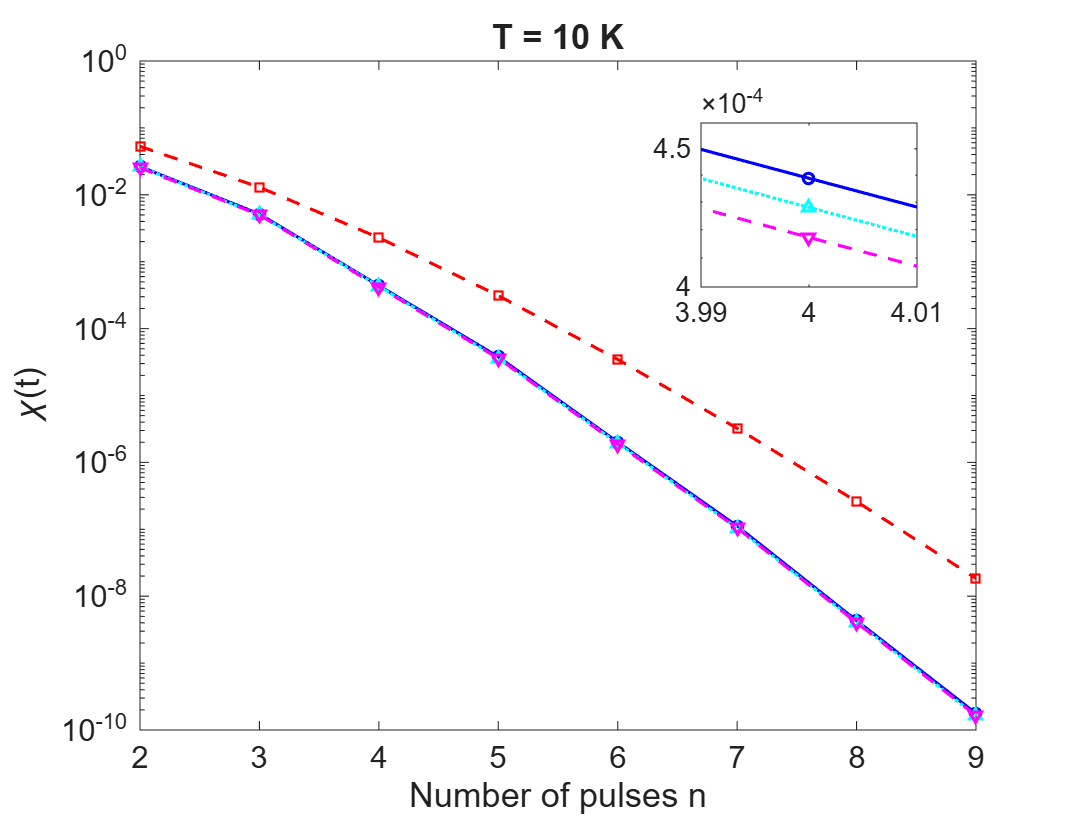}
\end{minipage}\\[1ex]
\begin{minipage}[t]{0.45\textwidth}
  \centering\textbf{(c)}\\[0.5ex]
  \includegraphics[width=\linewidth]{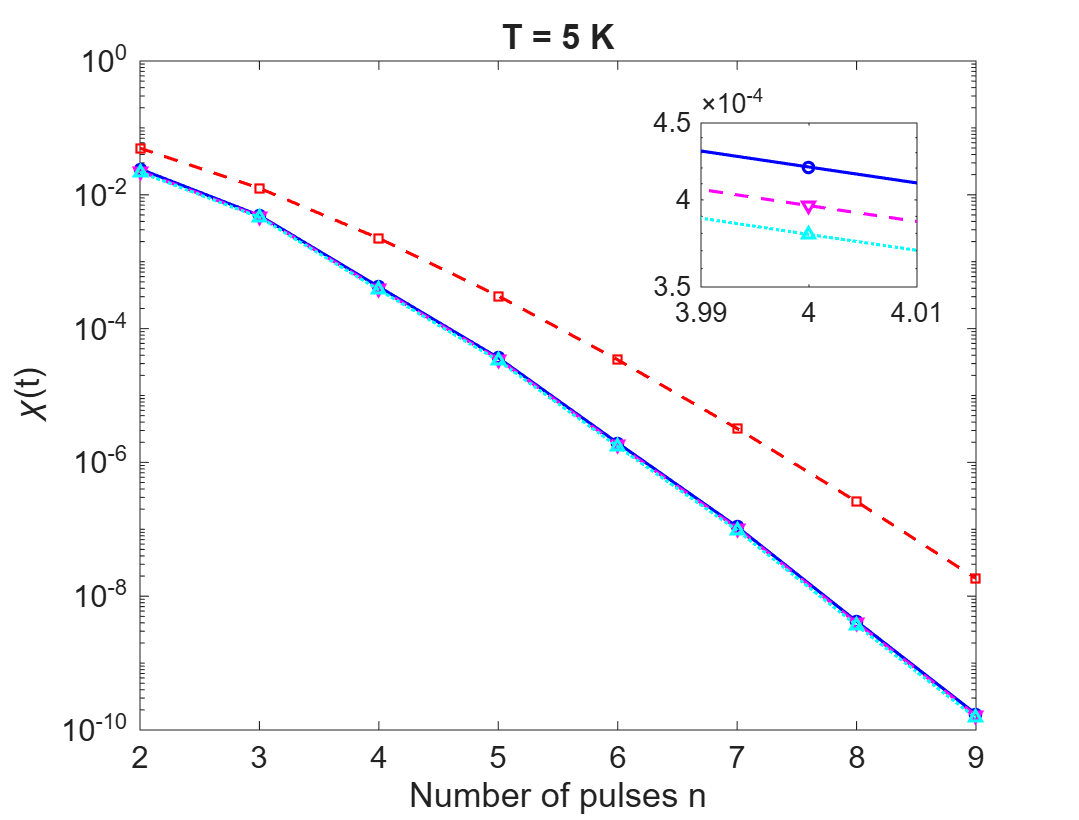}
\end{minipage}\hfill
\begin{minipage}[t]{0.45\textwidth}
  \centering\textbf{(d)}\\[0.5ex]
  \includegraphics[width=\linewidth]{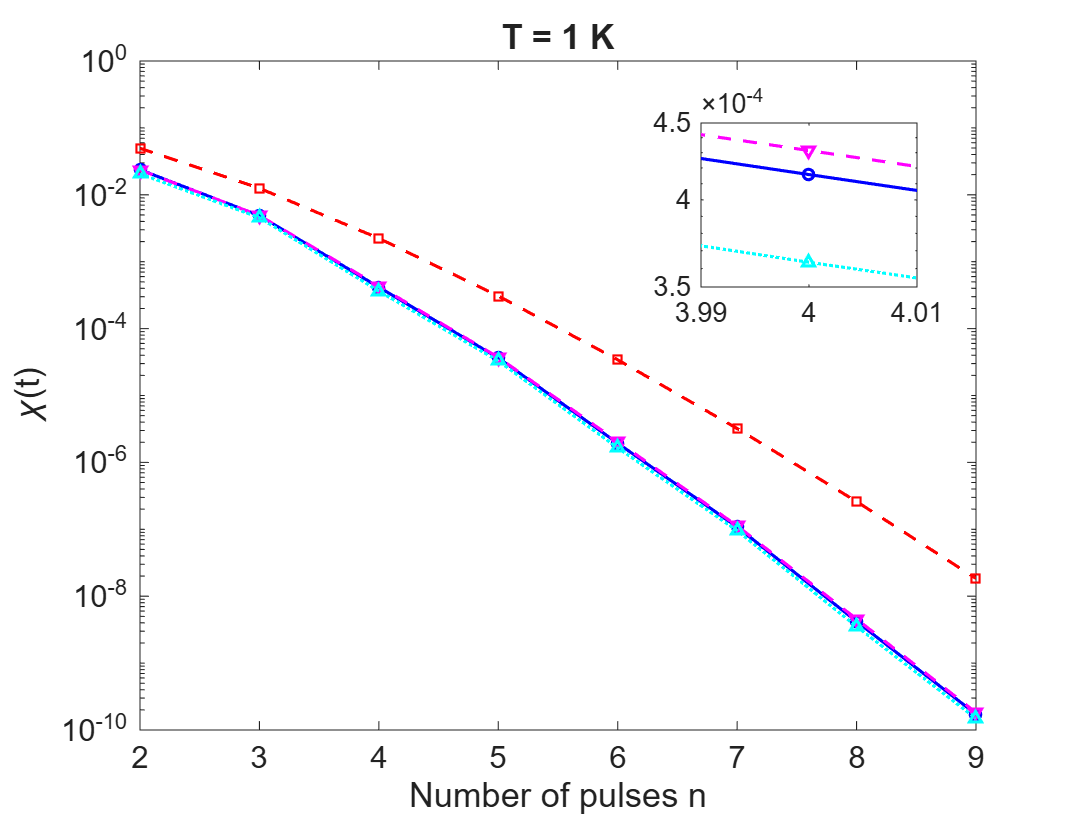}
\end{minipage}
\captionof{figure}{Decoherence function $\chi(t)$ for $t=1\ \text{ps}$ versus pulse number $n$, evaluated with the exact spectral kernel, for UDD (red squares), original GDD (blue circles), lower-temperature corrected GDD (magenta downward-pointing triangles), and very-low-temperature GDD (cyan upward-pointing triangles). Panels correspond to (a) $T=20\ \text{K}$, (b) $T=10\ \text{K}$, (c) $T=5\ \text{K}$, and (d) $T=1\ \text{K}$.}
\label{fig:t1T}
\end{center}

\clearpage
\begin{center}
\begin{minipage}[t]{0.45\textwidth}
  \centering\textbf{(a)}\\[0.5ex]
  \includegraphics[width=\linewidth]{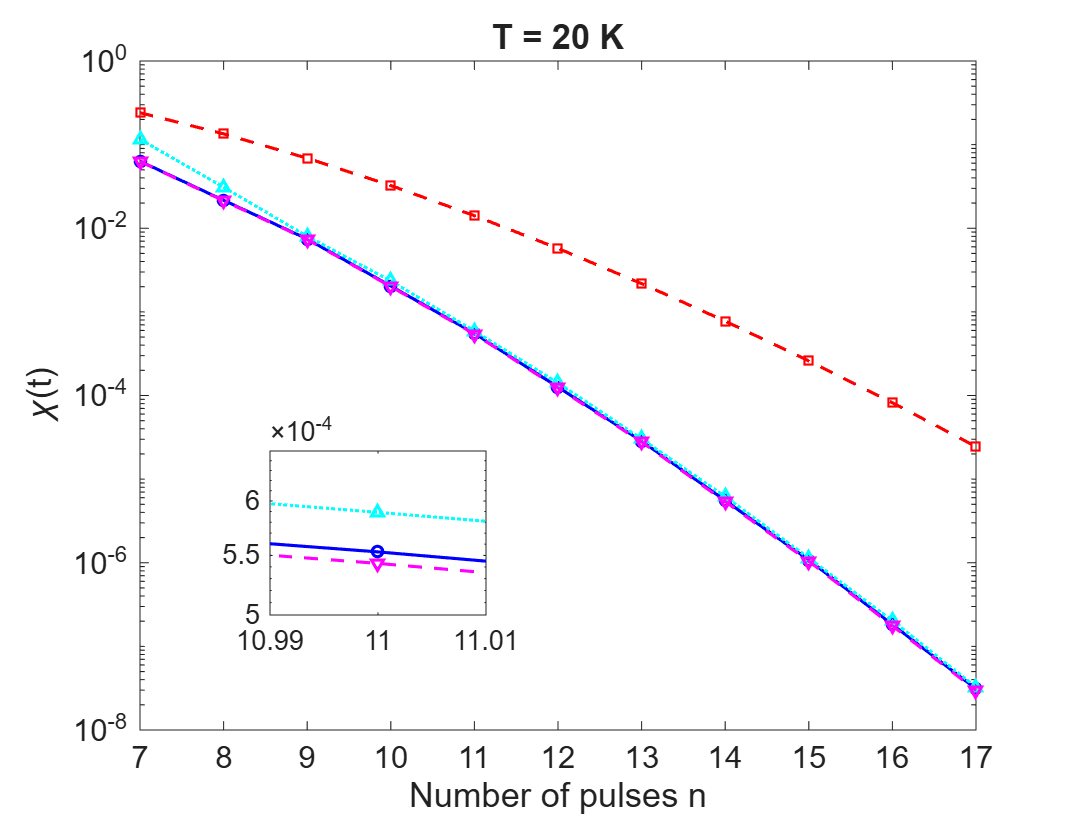}
\end{minipage}\hfill
\begin{minipage}[t]{0.45\textwidth}
  \centering\textbf{(b)}\\[0.5ex]
  \includegraphics[width=\linewidth]{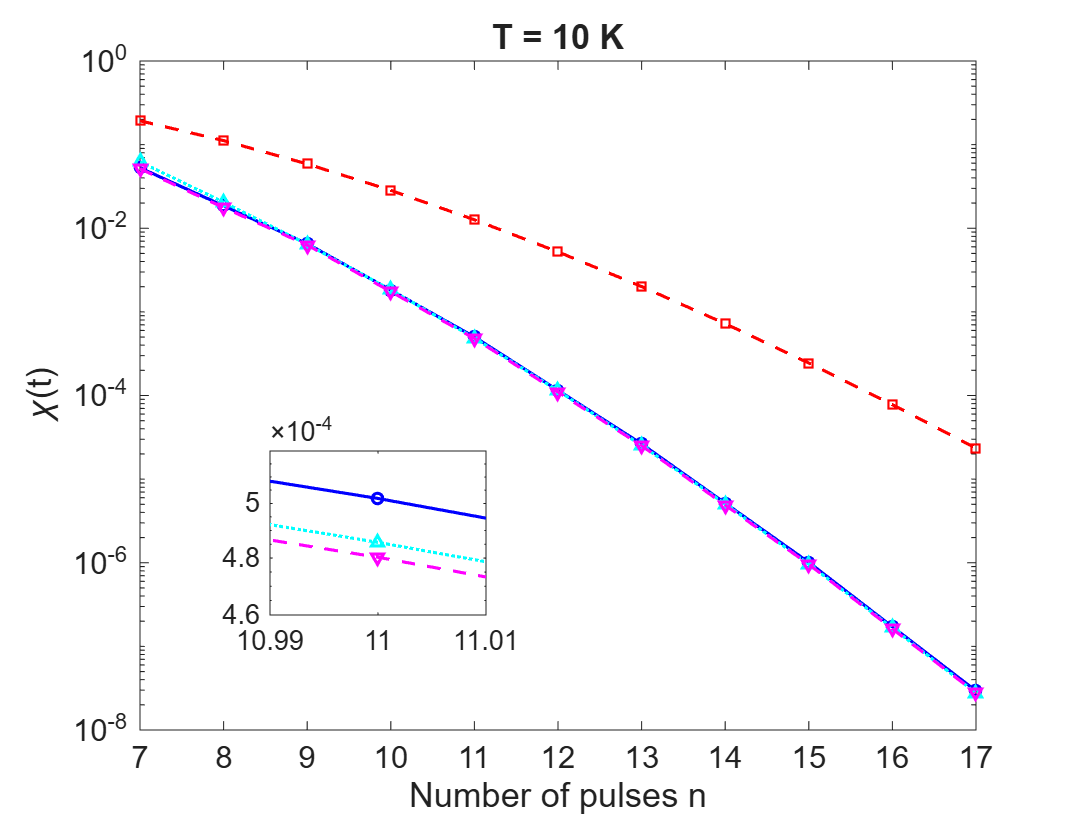}
\end{minipage}\\[1ex]
\begin{minipage}[t]{0.45\textwidth}
  \centering\textbf{(c)}\\[0.5ex]
  \includegraphics[width=\linewidth]{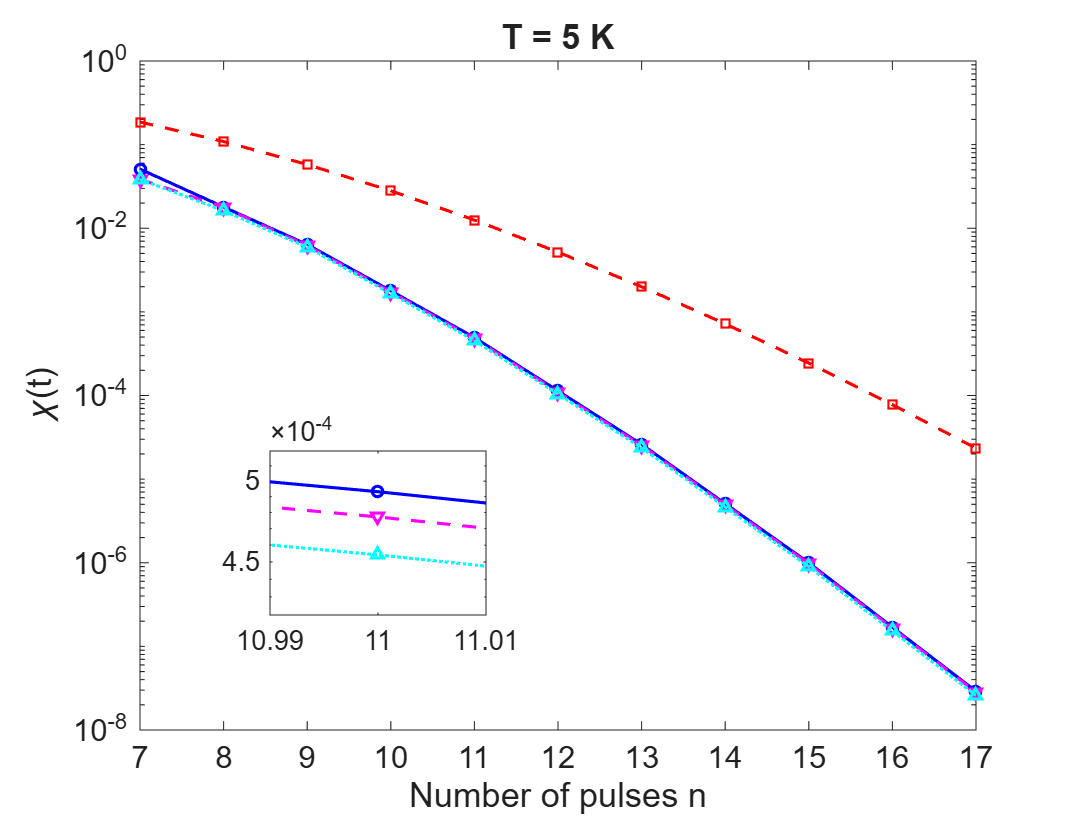}
\end{minipage}\hfill
\begin{minipage}[t]{0.45\textwidth}
  \centering\textbf{(d)}\\[0.5ex]
  \includegraphics[width=\linewidth]{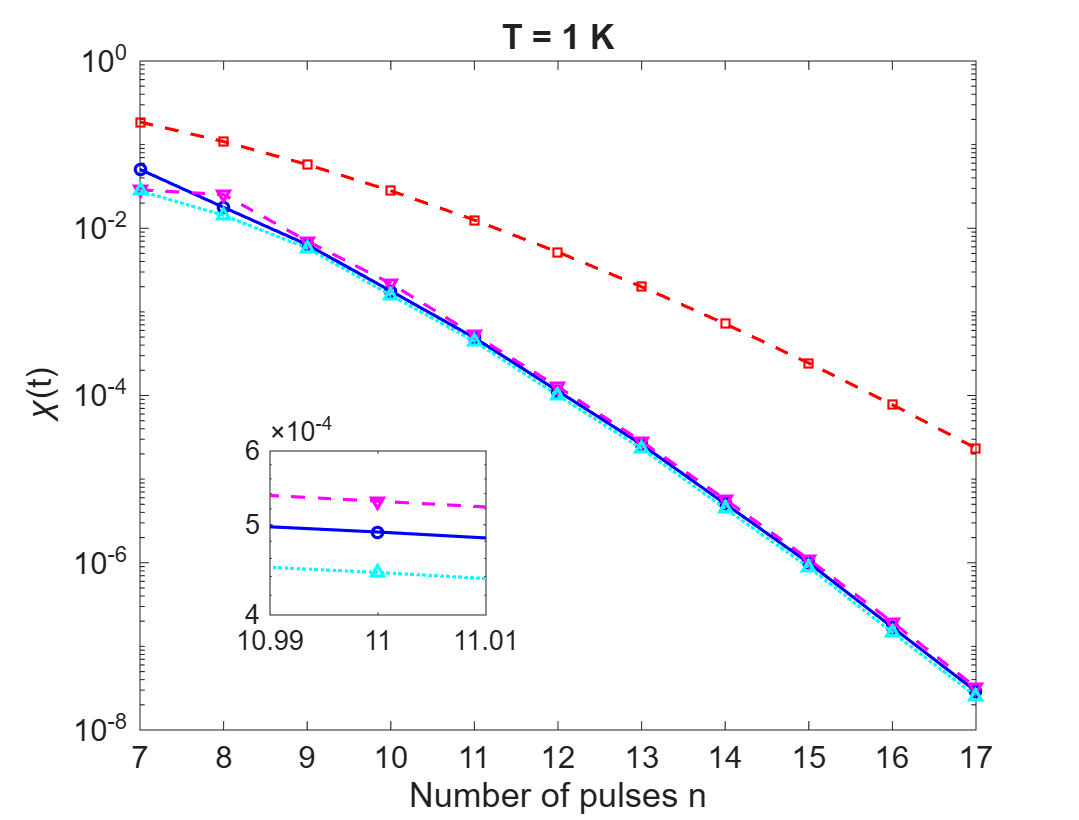}
\end{minipage}
\captionof{figure}{Decoherence function $\chi(t)$ for $t=3\ \text{ps}$ versus pulse number $n$, evaluated with the exact spectral kernel, for UDD (red squares), original GDD (blue circles), lower-temperature corrected GDD (magenta downward-pointing triangles), and very-low-temperature GDD (cyan upward-pointing triangles). Panels correspond to (a) $T=20\ \text{K}$, (b) $T=10\ \text{K}$, (c) $T=5\ \text{K}$, and (d) $T=1\ \text{K}$.}
\label{fig:t3T}
\end{center}

Figures \ref{fig:t1T} and \ref{fig:t3T} show the exact decoherence function for the optimized timings at $t=1$ and $3\ \text{ps}$, respectively. In this performance evaluation we use the exact spectral kernel (\ref{spectral}) in the integral (\ref{chi_int}), rather than the approximate kernels used to derive the timing equations. The four temperatures, $T=20,10,5,1\ \text{K}$, correspond to the marked cutoff-scale points in Fig. \ref{fig:approx}. The spectrum-adapted sequences, namely original GDD and its two temperature-adapted variants, outperform universal UDD in all displayed cases. The advantage over UDD becomes more pronounced for larger pulse numbers and for the longer evolution time. The same plots also show that more pulses are required to reach a given suppression level when the total evolution time is increased.

The differences within the GDD family are smaller than the differences between this family and UDD, but they follow a consistent temperature-dependent hierarchy. The insets around $n=4$ for $t=1\ \text{ps}$ and $n=11$ for $t=3\ \text{ps}$ show that the lower-temperature correction is best at $T=20$ and $10\ \text{K}$. At $T=5\ \text{K}$ the very-low-temperature sequence becomes competitive and slightly better in the displayed cases, while at $T=1\ \text{K}$ it is clearly favored. This ordering mirrors the validity of the approximations in Fig. \ref{fig:approx}: the corrected small-argument expansion is most useful at intermediate low temperatures, whereas the constant asymptote is appropriate only deep in the cryogenic regime.

To quantify this hierarchy without relying only on the insets, we define the relative change of the exact decoherence function with respect to original GDD as
\begin{equation}
\label{rel_improvement}
R_M(T)=100\frac{\chi_{\mathrm{GDD}}(T)-\chi_M(T)}{\chi_{\mathrm{GDD}}(T)},
\end{equation}
where $M$ denotes either the lower-temperature corrected sequence or the very-low-temperature sequence. Positive values of $R_M$ indicate improvement over original GDD, while negative values indicate that original GDD is preferable.

\begin{center}
  \includegraphics[width=0.92\textwidth]{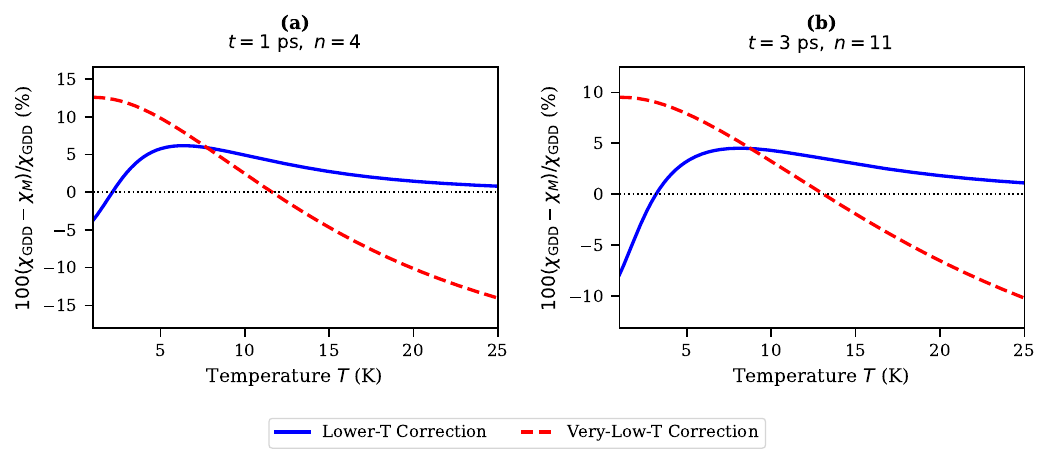}
  \vspace{-0.25cm}
  \captionof{figure}{Relative change of the exact decoherence function with respect to original GDD, defined in Eq. (\ref{rel_improvement}), for the lower-temperature corrected sequence and the very-low-temperature sequence. Positive values indicate improvement over original GDD. The two panels correspond to the representative pulse numbers used in the insets of Figs. \ref{fig:t1T} and \ref{fig:t3T}: (a) $t=1\ \mathrm{ps}$, $n=4$, and (b) $t=3\ \mathrm{ps}$, $n=11$.}
  \label{fig:relative_improvement}
\end{center}

Figure \ref{fig:relative_improvement} sweeps the bath temperature for the two representative pulse numbers emphasized in the insets of Figs. \ref{fig:t1T} and \ref{fig:t3T}. The lower-temperature correction gives a positive improvement over a broad intermediate range and reaches its maximum around several kelvin. The very-low-temperature sequence gives the largest improvement at the lowest temperatures, but becomes disadvantageous once the bath temperature is high enough that the constant approximation to $\coth(x/2)$ is no longer appropriate. The zero crossings in Fig. \ref{fig:relative_improvement} turn the close competition between the GDD variants into a practical design rule: original GDD is already robust, the first-correction sequence is preferable at intermediate low temperatures, and the very-low-temperature sequence should be used only when its asymptotic thermal assumption is justified.

One may also ask how close the analytical sequences are to a direct numerical minimization of the exact decoherence integral. Such an exact-kernel optimization is possible for moderate $n$, but it requires repeated quadrature during the search and gives less analytical structure than Eqs. (\ref{optimality}), (\ref{optimality_corrected}) and (\ref{optimality_vlt}). Table \ref{tab:exact_benchmark} benchmarks the two representative cases against a constrained minimization of Eq. (\ref{chi_int}) with the full kernel (\ref{spectral}). We denote the lower-temperature corrected and zero-temperature sequences by GDD-LT and GDD-0, respectively. In all listed cases the best analytical sequence lies within approximately 1.1\% of the direct exact optimum, and at $T=1\ \text{K}$ the GDD-0 sequence is essentially indistinguishable from it. On the other hand, the GDD-LT sequence is very close to the exact optimum for the higher temperature $T=20\ \text{K}$. Thus the temperature-adapted algebraic conditions provide not only a qualitative design rule, but also a quantitatively close surrogate for exact-kernel optimization while avoiding numerical quadrature in the timing-design step.

\begin{center}
\captionof{table}{Direct exact-kernel optimization benchmark. The exact optimum is obtained by constrained minimization of Eq. (\ref{chi_int}) with the full spectral kernel (\ref{spectral}); final values are re-evaluated on a dense quadrature grid. The gap is $100(\chi_{\rm best}-\chi_{\rm ex})/\chi_{\rm ex}$, where $\chi_{\rm best}$ is the smallest value among GDD, GDD-LT and GDD-0.}
\label{tab:exact_benchmark}
\begin{tabular}{cccccc}
\hline
$t$ (ps) & $n$ & $T$ (K) & Best sequence & $\chi_{\text{best}}$ gain over GDD (\%) & $\chi_{\text{best}}$ gap to exact (\%)\\
\hline
1 & 4 & 1 & GDD-0 & 12.58 & 0.00\\
& & 5 & GDD-0 & 9.81 & 0.32\\
& & 10 & GDD-LT & 4.91 & 0.71\\
& & 20 & GDD-LT & 1.45 & 0.03\\
3 & 11 & 1 & GDD-0 & 9.52 & 0.00\\
& & 5 & GDD-0 & 7.90 & 0.23\\
& & 10 & GDD-LT & 4.30 & 1.07\\
& & 20 & GDD-LT & 1.82 & 0.06\\
\hline
\end{tabular}
\end{center}

\section{Conclusion}
\label{sec:conclusion}

We studied temperature-adapted Gaussian dynamical decoupling for a quantum-dot qubit coupled to an acoustic-phonon bath with cubic spectral density and Gaussian cutoff. Starting from the recently introduced GDD construction \cite{StefanatosPaspalakisGDD}, we derived two analytical extensions of the pulse-timing equations: one obtained by retaining the first correction beyond the leading small-argument form of the thermal factor, and one obtained from its very-low-temperature asymptote. Both formulations avoid repeated numerical quadrature during timing optimization and preserve the computationally simple pairwise structure of GDD.

Exact evaluations of the decoherence function show that the temperature-adapted sequences improve suppression in the regimes where their thermal approximations are appropriate. The first-correction sequence is favored at intermediate low temperatures, whereas the asymptotic sequence becomes most effective at very low temperatures. The relative-improvement analysis quantifies this crossover and gives a practical rule for choosing between the original and temperature-adapted GDD timings. A direct exact-kernel optimization benchmark shows that the best analytical member of the GDD family remains very close to the exact numerical optimum for representative cases. At the same time, the performance differences within the GDD family remain moderate, confirming that the original spectrum-adapted GDD sequence is robust and that the temperature corrections act as controlled refinements rather than wholesale replacements.

The present results complement earlier studies of multipulse coherence protection in excitonic quantum dots \cite{Hodgson08,Hodgson10} by providing analytical, spectrum-adapted timing equations for the GaAs/InGaAs acoustic-phonon environment. Since optimized DD and locally optimized protocols have been implemented in other platforms \cite{Biercuk09}, and coherent optical manipulation of quantum-dot excitons can occur on picosecond time scales \cite{Kosarev20}, the temperature-adapted GDD sequences provide a concrete target for future studies that include realistic pulse constraints and finite-width effects. Practical experimental implementation of these temperature-adapted protocols relies on precise sub-picosecond pulse timing capabilities, while the lower-temperature protocol additionally requires stable temperature control.

\medskip
\bibliographystyle{elsarticle-num}
\bibliography{ref}

@article{Viola98,
  title = {Dynamical suppression of decoherence in two-state quantum systems},
  author = {Viola, Lorenza and Lloyd, Seth},
  journal = {Phys. Rev. A},
  volume = {58},
  issue = {4},
  pages = {2733--2744},
  numpages = {0},
  year = {1998},
  month = {Oct},
  publisher = {American Physical Society},
  doi = {10.1103/PhysRevA.58.2733},
  url = {https://link.aps.org/doi/10.1103/PhysRevA.58.2733}
}

@article{Ban98,
author = {Masashi Ban},
title = {Photon-echo technique for reducing the decoherence of a quantum bit},
journal = {Journal of Modern Optics},
volume = {45},
number = {11},
pages = {2315--2325},
year = {1998},
publisher = {Taylor \& Francis},
doi = {10.1080/09500349808231241},
URL = {https://doi.org/10.1080/09500349808231241},
}

@article{Kurizki08,
  title = {Optimal Dynamical Decoherence Control of a Qubit},
  author = {Gordon, Goren and Kurizki, Gershon and Lidar, Daniel A.},
  journal = {Phys. Rev. Lett.},
  volume = {101},
  issue = {1},
  pages = {010403},
  numpages = {4},
  year = {2008},
  month = {Jul},
  publisher = {American Physical Society},
  doi = {10.1103/PhysRevLett.101.010403},
  url = {https://link.aps.org/doi/10.1103/PhysRevLett.101.010403}
}

@article{Capellaro06,
    author = {Cappellaro, P. and Hodges, J. S. and Havel, T. F. and Cory, D. G.},
    title = {Principles of control for decoherence-free subsystems},
    journal = {The Journal of Chemical Physics},
    volume = {125},
    number = {4},
    pages = {044514},
    year = {2006},
    month = {07},
    issn = {0021-9606},
    doi = {10.1063/1.2216702},
    url = {https://doi.org/10.1063/1.2216702},
}

@article{Witzel07,
  title = {Multiple-Pulse Coherence Enhancement of Solid State Spin Qubits},
  author = {Witzel, W. M. and Sarma, S. Das},
  journal = {Phys. Rev. Lett.},
  volume = {98},
  issue = {7},
  pages = {077601},
  numpages = {4},
  year = {2007},
  month = {Feb},
  publisher = {American Physical Society},
  doi = {10.1103/PhysRevLett.98.077601},
  url = {https://link.aps.org/doi/10.1103/PhysRevLett.98.077601}
}

@article{Viola05,
  title = {Random Decoupling Schemes for Quantum Dynamical Control and Error Suppression},
  author = {Viola, Lorenza and Knill, Emanuel},
  journal = {Phys. Rev. Lett.},
  volume = {94},
  issue = {6},
  pages = {060502},
  numpages = {4},
  year = {2005},
  month = {Feb},
  publisher = {American Physical Society},
  doi = {10.1103/PhysRevLett.94.060502},
  url = {https://link.aps.org/doi/10.1103/PhysRevLett.94.060502}
}

@article{Lidar05,
  title = {Fault-Tolerant Quantum Dynamical Decoupling},
  author = {Khodjasteh, K. and Lidar, D. A.},
  journal = {Phys. Rev. Lett.},
  volume = {95},
  issue = {18},
  pages = {180501},
  numpages = {4},
  year = {2005},
  month = {Oct},
  publisher = {American Physical Society},
  doi = {10.1103/PhysRevLett.95.180501},
  url = {https://link.aps.org/doi/10.1103/PhysRevLett.95.180501}
}

@article{Kern05,
  title = {Controlling Quantum Systems by Embedded Dynamical Decoupling Schemes},
  author = {Kern, O. and Alber, G.},
  journal = {Phys. Rev. Lett.},
  volume = {95},
  issue = {25},
  pages = {250501},
  numpages = {4},
  year = {2005},
  month = {Dec},
  publisher = {American Physical Society},
  doi = {10.1103/PhysRevLett.95.250501},
  url = {https://link.aps.org/doi/10.1103/PhysRevLett.95.250501}
}

@article{Uys09,
  title = {Optimized Noise Filtration through Dynamical Decoupling},
  author = {Uys, Hermann and Biercuk, Michael J. and Bollinger, John J.},
  journal = {Phys. Rev. Lett.},
  volume = {103},
  issue = {4},
  pages = {040501},
  numpages = {4},
  year = {2009},
  month = {Jul},
  publisher = {American Physical Society},
  doi = {10.1103/PhysRevLett.103.040501},
  url = {https://link.aps.org/doi/10.1103/PhysRevLett.103.040501}
}

@article{Sarma08,
  title = {How to enhance dephasing time in superconducting qubits},
  author = {Cywi\ifmmode \acute{n}\else \'{n}\fi{}ski, \L{}ukasz and Lutchyn, Roman M. and Nave, Cody P. and Das Sarma, S.},
  journal = {Phys. Rev. B},
  volume = {77},
  issue = {17},
  pages = {174509},
  numpages = {11},
  year = {2008},
  month = {May},
  publisher = {American Physical Society},
  doi = {10.1103/PhysRevB.77.174509},
  url = {https://link.aps.org/doi/10.1103/PhysRevB.77.174509}
}

@Article{Biercuk09,
author={Biercuk, Michael J.
and Uys, Hermann
and VanDevender, Aaron P.
and Shiga, Nobuyasu
and Itano, Wayne M.
and Bollinger, John J.},
title={Optimized dynamical decoupling in a model quantum memory},
journal={Nature},
year={2009},
month={Apr},
day={01},
volume={458},
number={7241},
pages={996-1000},
issn={1476-4687},
doi={10.1038/nature07951},
url={https://doi.org/10.1038/nature07951}
}

@article{Hanh50,
  title = {Spin Echoes},
  author = {Hahn, E. L.},
  journal = {Phys. Rev.},
  volume = {80},
  issue = {4},
  pages = {580--594},
  numpages = {0},
  year = {1950},
  month = {Nov},
  publisher = {American Physical Society},
  doi = {10.1103/PhysRev.80.580},
  url = {https://link.aps.org/doi/10.1103/PhysRev.80.580}
}

@article{Purcell54,
  title = {Effects of Diffusion on Free Precession in Nuclear Magnetic Resonance Experiments},
  author = {Carr, H. Y. and Purcell, E. M.},
  journal = {Phys. Rev.},
  volume = {94},
  issue = {3},
  pages = {630--638},
  numpages = {0},
  year = {1954},
  month = {May},
  publisher = {American Physical Society},
  doi = {10.1103/PhysRev.94.630},
  url = {https://link.aps.org/doi/10.1103/PhysRev.94.630}
}

@article{Meiboom58,
    author = {Meiboom, S. and Gill, D.},
    title = {Modified Spin‐Echo Method for Measuring Nuclear Relaxation Times},
    journal = {Review of Scientific Instruments},
    volume = {29},
    number = {8},
    pages = {688-691},
    year = {1958},
    month = {08},
    issn = {0034-6748},
    doi = {10.1063/1.1716296},
    url = {https://doi.org/10.1063/1.1716296}
}

@article{UhrigPRL07,
  title = {Keeping a Quantum Bit Alive by Optimized $\ensuremath{\pi}$-Pulse Sequences},
  author = {Uhrig, G\"otz S.},
  journal = {Phys. Rev. Lett.},
  volume = {98},
  issue = {10},
  pages = {100504},
  numpages = {4},
  year = {2007},
  month = {Mar},
  publisher = {American Physical Society},
  doi = {10.1103/PhysRevLett.98.100504},
  url = {https://link.aps.org/doi/10.1103/PhysRevLett.98.100504}
}

@article{Uhrig08,
doi = {10.1088/1367-2630/10/8/083024},
url = {https://doi.org/10.1088/1367-2630/10/8/083024},
year = {2008},
month = {aug},
publisher = {},
volume = {10},
number = {8},
pages = {083024},
author = {Uhrig, Götz S},
title = {Exact results on dynamical decoupling by $\pi$ pulses in quantum information processes},
journal = {New Journal of Physics}
}

@article{Pasini10,
  title = {Optimized dynamical decoupling for power-law noise spectra},
  author = {Pasini, S. and Uhrig, G. S.},
  journal = {Phys. Rev. A},
  volume = {81},
  issue = {1},
  pages = {012309},
  numpages = {9},
  year = {2010},
  month = {Jan},
  publisher = {American Physical Society},
  doi = {10.1103/PhysRevA.81.012309},
  url = {https://link.aps.org/doi/10.1103/PhysRevA.81.012309}
}

@article{Pan10,
  title = {Optimal dynamical decoupling sequence for the Ohmic spectrum},
  author = {Pan, Yu and Xi, Zai-Rong and Cui, Wei},
  journal = {Phys. Rev. A},
  volume = {81},
  issue = {2},
  pages = {022309},
  numpages = {5},
  year = {2010},
  month = {Feb},
  publisher = {American Physical Society},
  doi = {10.1103/PhysRevA.81.022309},
  url = {https://link.aps.org/doi/10.1103/PhysRevA.81.022309}
}

@Article{Du09,
author={Du, Jiangfeng
and Rong, Xing
and Zhao, Nan
and Wang, Ya
and Yang, Jiahui
and Liu, R. B.},
title={Preserving electron spin coherence in solids by optimal dynamical decoupling},
journal={Nature},
year={2009},
month={Oct},
day={01},
volume={461},
number={7268},
pages={1265-1268},
issn={1476-4687},
doi={10.1038/nature08470},
url={https://doi.org/10.1038/nature08470}
}

@article{Lange10,
author = {G. de Lange  and Z. H. Wang  and D. Ristè  and V. V. Dobrovitski  and R. Hanson },
title = {Universal Dynamical Decoupling of a Single Solid-State Spin from a Spin Bath},
journal = {Science},
volume = {330},
number = {6000},
pages = {60-63},
year = {2010},
doi = {10.1126/science.1192739},
URL = {https://www.science.org/doi/abs/10.1126/science.1192739},
eprint = {https://www.science.org/doi/pdf/10.1126/science.1192739}
}

@article{Ramsay10b,
  title = {Phonon-Induced Rabi-Frequency Renormalization of Optically Driven Single $\mathrm{InGaAs}/\mathrm{GaAs}$ Quantum Dots},
  author = {Ramsay, A. J. and Godden, T. M. and Boyle, S. J. and Gauger, E. M. and Nazir, A. and Lovett, B. W. and Fox, A. M. and Skolnick, M. S.},
  journal = {Phys. Rev. Lett.},
  volume = {105},
  issue = {17},
  pages = {177402},
  numpages = {4},
  year = {2010},
  month = {Oct},
  publisher = {American Physical Society},
  doi = {10.1103/PhysRevLett.105.177402},
  url = {https://link.aps.org/doi/10.1103/PhysRevLett.105.177402}
}

@article{Ramsay11,
    author = {Ramsay, A. J. and Godden, T. M. and Boyle, S. J. and Gauger, E. M. and Nazir, A. and Lovett, B. W. and Gopal, Achanta Venu and Fox, A. M. and Skolnick, M. S.},
    title = {Effect of detuning on the phonon induced dephasing of optically driven InGaAs/GaAs quantum dots},
    journal = {Journal of Applied Physics},
    volume = {109},
    number = {10},
    pages = {102415},
    year = {2011},
    month = {05},
    issn = {0021-8979},
    doi = {10.1063/1.3577963},
    url = {https://doi.org/10.1063/1.3577963},
}

@article{Nazir16,
doi = {10.1088/0953-8984/28/10/103002},
url = {https://doi.org/10.1088/0953-8984/28/10/103002},
year = {2016},
month = {feb},
publisher = {IOP Publishing},
volume = {28},
number = {10},
pages = {103002},
author = {Nazir, Ahsan and McCutcheon, Dara P S},
title = {Modelling exciton–phonon interactions in optically driven quantum dots},
journal = {Journal of Physics: Condensed Matter}
}

@article{Luker19,
doi = {10.1088/1361-6641/ab1c14},
url = {https://doi.org/10.1088/1361-6641/ab1c14},
year = {2019},
month = {may},
publisher = {IOP Publishing},
volume = {34},
number = {6},
pages = {063002},
author = {Lüker, Sebastian and Reiter, Doris E},
title = {A review on optical excitation of semiconductor quantum dots under the influence of phonons},
journal = {Semiconductor Science and Technology}
}

@Article{BurgarthDD1,
	title={{Efficiency of dynamical decoupling for (almost) any spin–boson model}},
	author={Alexander Hahn and Daniel Burgarth and Davide Lonigro},
	journal={SciPost Phys.},
	volume={19},
	pages={035},
	year={2025},
	publisher={SciPost},
	doi={10.21468/SciPostPhys.19.2.035},
	url={https://scipost.org/10.21468/SciPostPhys.19.2.035},
}

@article{Lidar13,
  title = {Optimized dynamical decoupling via genetic algorithms},
  author = {Quiroz, Gregory and Lidar, Daniel A.},
  journal = {Phys. Rev. A},
  volume = {88},
  issue = {5},
  pages = {052306},
  numpages = {25},
  year = {2013},
  month = {Nov},
  publisher = {American Physical Society},
  doi = {10.1103/PhysRevA.88.052306},
  url = {https://link.aps.org/doi/10.1103/PhysRevA.88.052306}
}

@article{Moritz17,
  title = {Using recurrent neural networks to optimize dynamical decoupling for quantum memory},
  author = {August, Moritz and Ni, Xiaotong},
  journal = {Phys. Rev. A},
  volume = {95},
  issue = {1},
  pages = {012335},
  numpages = {15},
  year = {2017},
  month = {Jan},
  publisher = {American Physical Society},
  doi = {10.1103/PhysRevA.95.012335},
  url = {https://link.aps.org/doi/10.1103/PhysRevA.95.012335}
}

@article{Cappellaro18,
  title = {Optimal Control for One-Qubit Quantum Sensing},
  author = {Poggiali, F. and Cappellaro, P. and Fabbri, N.},
  journal = {Phys. Rev. X},
  volume = {8},
  issue = {2},
  pages = {021059},
  numpages = {13},
  year = {2018},
  month = {Jun},
  publisher = {American Physical Society},
  doi = {10.1103/PhysRevX.8.021059},
  url = {https://link.aps.org/doi/10.1103/PhysRevX.8.021059}
}

@article{Yang22,
  title = {Robust Dynamical Decoupling for the Manipulation of a Spin Network Via a Single Spin},
  author = {Yang, Xiaodong and Ge, Yunrui and Zhang, Bo and Li, Jun},
  journal = {Phys. Rev. Appl.},
  volume = {18},
  issue = {5},
  pages = {054075},
  numpages = {10},
  year = {2022},
  month = {Nov},
  publisher = {American Physical Society},
  doi = {10.1103/PhysRevApplied.18.054075},
  url = {https://link.aps.org/doi/10.1103/PhysRevApplied.18.054075}
}

@article{Cai22,
  title = {Optimizing continuous dynamical decoupling with machine learning},
  author = {Cai, Miao and Xia, Keyu},
  journal = {Phys. Rev. A},
  volume = {106},
  issue = {4},
  pages = {042434},
  numpages = {10},
  year = {2022},
  month = {Oct},
  publisher = {American Physical Society},
  doi = {10.1103/PhysRevA.106.042434},
  url = {https://link.aps.org/doi/10.1103/PhysRevA.106.042434}
}

@article{Morazotti24,
  title = {Optimized continuous dynamical decoupling via differential geometry and machine learning},
  author = {Morazotti, Nicolas Andr\'e da Costa and da Silva, Adonai Hil\'ario and Audi, Gabriel and Fanchini, Felipe Fernandes and Napolitano, Reginaldo de Jesus},
  journal = {Phys. Rev. A},
  volume = {110},
  issue = {4},
  pages = {042601},
  numpages = {14},
  year = {2024},
  month = {Oct},
  publisher = {American Physical Society},
  doi = {10.1103/PhysRevA.110.042601},
  url = {https://link.aps.org/doi/10.1103/PhysRevA.110.042601}
}

@article{Peng22,
  title = {Deep Reinforcement Learning for Quantum Hamiltonian Engineering},
  author = {Peng, Pai and Huang, Xiaoyang and Yin, Chao and Joseph, Linta and Ramanathan, Chandrasekhar and Cappellaro, Paola},
  journal = {Phys. Rev. Appl.},
  volume = {18},
  issue = {2},
  pages = {024033},
  numpages = {16},
  year = {2022},
  month = {Aug},
  publisher = {American Physical Society},
  doi = {10.1103/PhysRevApplied.18.024033},
  url = {https://link.aps.org/doi/10.1103/PhysRevApplied.18.024033}
}

@book{Michler17,
  editor    = {Peter Michler},
  title     = {Quantum Dots for Quantum Information Technologies},
  publisher = {Springer Cham},
  year      = {2017},
  edition   = {1},
  series    = {Nano-Optics and Nanophotonics},
  isbn      = {978-3-319-56378-7}
}

@Article{Senellart17,
author={Senellart, Pascale
and Solomon, Glenn
and White, Andrew},
title={High-performance semiconductor quantum-dot single-photon sources},
journal={Nature Nanotechnology},
year={2017},
month={Nov},
day={01},
volume={12},
number={11},
pages={1026-1039},
issn={1748-3395},
doi={10.1038/nnano.2017.218},
url={https://doi.org/10.1038/nnano.2017.218}
}

@article{Burkard23,
  title = {Semiconductor spin qubits},
  author = {Burkard, Guido and Ladd, Thaddeus D. and Pan, Andrew and Nichol, John M. and Petta, Jason R.},
  journal = {Rev. Mod. Phys.},
  volume = {95},
  issue = {2},
  pages = {025003},
  numpages = {58},
  year = {2023},
  month = {Jun},
  publisher = {American Physical Society},
  doi = {10.1103/RevModPhys.95.025003},
  url = {https://link.aps.org/doi/10.1103/RevModPhys.95.025003}
}

@Article{Jing14,
author={Jing, Jun
and Bishop, C. Allen
and Wu, Lian-Ao},
title={Nonperturbative dynamical decoupling with random control},
journal={Scientific Reports},
year={2014},
month={Aug},
day={29},
volume={4},
number={1},
pages={6229},
issn={2045-2322},
doi={10.1038/srep06229},
url={https://doi.org/10.1038/srep06229}
}

@Article{Lopez22,
AUTHOR = {Mena López, Arturo and Wu, Lian-Ao},
TITLE = {Protectability of IBMQ Qubits by Dynamical Decoupling Technique},
JOURNAL = {Symmetry},
VOLUME = {15},
YEAR = {2023},
NUMBER = {1},
ARTICLE-NUMBER = {62},
URL = {https://www.mdpi.com/2073-8994/15/1/62},
ISSN = {2073-8994},
DOI = {10.3390/sym15010062}
}

@article{Ezzell23,
  title = {Dynamical decoupling for superconducting qubits: A performance survey},
  author = {Ezzell, Nic and Pokharel, Bibek and Tewala, Lina and Quiroz, Gregory and Lidar, Daniel A.},
  journal = {Phys. Rev. Appl.},
  volume = {20},
  issue = {6},
  pages = {064027},
  numpages = {42},
  year = {2023},
  month = {Dec},
  publisher = {American Physical Society},
  doi = {10.1103/PhysRevApplied.20.064027},
  url = {https://link.aps.org/doi/10.1103/PhysRevApplied.20.064027}
}

@article{West10,
  title = {Near-Optimal Dynamical Decoupling of a Qubit},
  author = {West, Jacob R. and Fong, Bryan H. and Lidar, Daniel A.},
  journal = {Phys. Rev. Lett.},
  volume = {104},
  issue = {13},
  pages = {130501},
  numpages = {4},
  year = {2010},
  month = {Apr},
  publisher = {American Physical Society},
  doi = {10.1103/PhysRevLett.104.130501},
  url = {https://link.aps.org/doi/10.1103/PhysRevLett.104.130501}
}

@article{Genov17,
  title = {Arbitrarily Accurate Pulse Sequences for Robust Dynamical Decoupling},
  author = {Genov, Genko T. and Schraft, Daniel and Vitanov, Nikolay V. and Halfmann, Thomas},
  journal = {Phys. Rev. Lett.},
  volume = {118},
  issue = {13},
  pages = {133202},
  numpages = {5},
  year = {2017},
  month = {Mar},
  publisher = {American Physical Society},
  doi = {10.1103/PhysRevLett.118.133202},
  url = {https://link.aps.org/doi/10.1103/PhysRevLett.118.133202}
}

@article{Wang25,
author = {Wang, Gangcheng and Wu, Chunfeng and Sun, Chunfang and Feng, Xun-Li},
title = {Protecting Quantum Gates from Arbitrary Single- and Two-Qubit Errors},
journal = {Advanced Quantum Technologies},
volume = {8},
number = {10},
pages = {2500041},
doi = {https://doi.org/10.1002/qute.202500041},
url = {https://advanced.onlinelibrary.wiley.com/doi/abs/10.1002/qute.202500041},
eprint = {https://advanced.onlinelibrary.wiley.com/doi/pdf/10.1002/qute.202500041},
year = {2025}
}

@article{UhrigErr,
  title = {Erratum: Keeping a Quantum Bit Alive by Optimized $\ensuremath{\pi}$-Pulse Sequences [Phys. Rev. Lett. 98, 100504 (2007)]},
  author = {Uhrig, G\"otz S.},
  journal = {Phys. Rev. Lett.},
  volume = {106},
  issue = {12},
  pages = {129901},
  numpages = {2},
  year = {2011},
  month = {Mar},
  publisher = {American Physical Society},
  doi = {10.1103/PhysRevLett.106.129901},
  url = {https://link.aps.org/doi/10.1103/PhysRevLett.106.129901}
}

@misc{NIST:DLMF,
         key = "{\relax DLMF}",
       title = "{\it NIST Digital Library of Mathematical Functions}",
howpublished = "\url{https://dlmf.nist.gov/}, Release 1.2.6 of 2026-03-15",
         url = "https://dlmf.nist.gov/",
        note = "{F.~W.~J. Olver, A.~B. {Olde Daalhuis}, D.~W. Lozier, B.~I. Schneider,
                R.~F. Boisvert, C.~W. Clark, B.~R. Miller, B.~V. Saunders,
                H.~S. Cohl, and M.~A. McClain, eds.}"}

@article{StefanatosPaspalakisGDD,
title = {Optimal dynamical decoupling of a quantum-dot qubit from a phonon bath},
journal = {Annals of Physics},
volume = {494},
pages = {170628},
year = {2026},
issn = {0003-4916},
doi = {https://doi.org/10.1016/j.aop.2026.170628},
url = {https://www.sciencedirect.com/science/article/pii/S0003491626002873},
author = {D. Stefanatos and E. Paspalakis}
}

@article{Hodgson08,
  title = {Decoherence-protected storage of exciton qubits through ultrafast multipulse control},
  author = {Hodgson, Thomas E. and Viola, Lorenza and D'Amico, Irene},
  journal = {Phys. Rev. B},
  volume = {78},
  issue = {16},
  pages = {165311},
  numpages = {11},
  year = {2008},
  month = {Oct},
  publisher = {American Physical Society},
  doi = {10.1103/PhysRevB.78.165311},
  url = {https://link.aps.org/doi/10.1103/PhysRevB.78.165311}
}

@article{Hodgson10,
  title = {Towards optimized suppression of dephasing in systems subject to pulse timing constraints},
  author = {Hodgson, Thomas E. and Viola, Lorenza and D'Amico, Irene},
  journal = {Phys. Rev. A},
  volume = {81},
  issue = {6},
  pages = {062321},
  numpages = {17},
  year = {2010},
  month = {Jun},
  publisher = {American Physical Society},
  doi = {10.1103/PhysRevA.81.062321},
  url = {https://link.aps.org/doi/10.1103/PhysRevA.81.062321}
}

@article{Kosarev20,
  title = {Accurate photon echo timing by optical freezing of exciton dephasing and rephasing in quantum dots},
  author = {Kosarev, Alexander N. and Rose, Hendrik and Poltavtsev, Sergey V. and Reichelt, Matthias and Schneider, Christian and Kamp, Martin and H{\"o}fling, Sven and Bayer, Manfred and Meier, Torsten and Akimov, Ilya A.},
  journal = {Communications Physics},
  volume = {3},
  pages = {228},
  year = {2020},
  doi = {10.1038/s42005-020-00491-2},
  url = {https://doi.org/10.1038/s42005-020-00491-2}
}

\end{document}